\documentclass[conference]{IEEEtran}

\usepackage{amsmath,amssymb,amsfonts}
\usepackage{mathtools}

\usepackage{graphicx}
\usepackage{booktabs}
\usepackage{multirow}
\usepackage{siunitx}
\usepackage{booktabs}

\usepackage{algorithm}
\usepackage{algpseudocode}
\algrenewcommand{\algorithmicrequire}{\textbf{Input:}}
\algrenewcommand{\algorithmicensure}{\textbf{Return:}}

\usepackage{cite}
\usepackage{xcolor}
\usepackage[hidelinks]{hyperref}

\begin{document}

\title{Optimizing the Restoration of Stranded Electric Vehicles Using Mobile Energy Storage Systems and Vehicle-to-Vehicle Charging}

\author{
Ali Abbasi, Kyri Baker\\
\textit{University of Colorado Boulder}\\
Boulder, CO, USA\\
\{ali.abbasi, kyri\}@colorado.edu
}

\maketitle

\begin{abstract}
Disaster-related power outages can disrupt electricity supply and charging infrastructure, leaving electric vehicles (EVs) stranded and particularly restrict mobility during emergency response and recovery. Timely rescue of these vehicles helps with protecting their occupants and enabling early evacuation and access to essential services. Immediate assistance is therefore essential to restore the mobility of affected vehicles.
Mobile energy storage systems (MESSs) offer an attractive resilience resource due to their flexibility. They can be especially useful in restoring stranded EVs because their mobility enables stored energy to be delivered directly to stranded vehicles.
Personal EVs can also play a supplement role in the restoration program although this participation may impose inconvenience on the owners. 
To account for the balance between different cost terms, in this paper we introduce a unified optimization framework that coordinates both helper types through a weighted objective including latency, traction energy consumption, and inconvenience. The problem is formulated as a MILP to determine assignments, visiting sequences, and recharging decisions under energy and operational constraints. 
To reduce the computational effort, the problem is then reformulated using feasible routes, and a branch-and-price solution method is developed that combines column generation with branch-and-bound and proximity-based initialization. 
Simulated case studies are conducted on a bidirectional road network with 131 nodes and 218 links to compare the computational performance of the two proposed approaches and study sensitivity analysis to various parameters of the problem, like trade-offs among cost terms, or the number of units.
\end{abstract}


\section*{Nomenclature}

\begingroup
\small
\begin{IEEEdescription}[
    \IEEEsetlabelwidth{$\gamma_s^{\mathrm{str}}$}
    \IEEEusemathlabelsep
]
\setlength{\itemsep}{2pt}

\item[$\mathcal{E}^{\mathrm{str}}$]
Set of stranded EVs.

\item[$\mathcal{E}^{\mathrm{chg}}$]
Set of volunteer charged EVs.

\item[$\mathcal{M}$]
Set of mobile energy storage units.

\item[$\mathcal{G}$]
Set of charging stations.

\item[$\mathcal{H}$]
Set of helper units,
$\mathcal{H}=\mathcal{M}\cup\mathcal{E}^{\mathrm{chg}}$.

\item[$\mathcal{N}$]
Set of transportation nodes.

\item[$\mathcal{A}^{T}$]
Set of surviving road edges.

\item[$s$]
Index of stranded EVs.

\item[$h$]
Index of helper units.

\item[$g$]
Index of charging stations.

\item[$v$]
Index of visit nodes, including stranded EVs and charging stations.

\item[$\alpha$]
Weight of latency cost.

\item[$\beta$]
Weight of traction energy cost.

\item[$\gamma$]
Weight of inconvenience cost.

\item[$E_s^d$]
Energy demand of stranded EV $s$ (kWh).

\item[$\gamma_s^{\mathrm{str}}$]
Priority rate of stranded EV $s$.

\item[$\eta_h$]
Inconvenience rate of helper unit $h$.

\item[$B_h$]
Battery capacity of helper $h$ (kWh).

\item[$E_h^{0}$]
Initial energy of helper $h$ (kWh).

\item[$\underline{E}_h$]
Protected energy reserve of helper $h$ (kWh).

\item[$d_{uv}$]
Road distance between nodes $u$ and $v$ (km).

\item[$\tau_{uv}^{h}$]
Travel time of helper $h$ between nodes $u$ and $v$ (min).

\item[$\epsilon_{uv}^{h}$]
Traction energy consumed by helper $h$ between nodes $u$ and $v$ (kWh).

\item[$P_h^{\mathrm{tr}}$]
Transfer power of helper $h$ (kW).

\item[$P_g^{\mathrm{ch}}$]
Recharge power at charging station $g$ (kW).

\item[$\xi_h$]
Energy transfer efficiency of helper $h$.

\end{IEEEdescription}
\endgroup

\section{Introduction}
\label{sec:Introduction}

Weather-related disasters increasingly threaten the resilience of energy and transportation infrastructure \cite{shi2022enhancing}. As these threats have increased in both intensity and frequency \cite{paul2024resilience}, resilience has become a central objective in the planning and operation of electric vehicles (EV) infrastructure \cite{ge2019co}.
Electric vehicles are particularly vulnerable to disaster-related outages as these conditions can make many charging stations unavailable, while overwhelming the remaining facilities \cite{adderly2018electric}. Vehicles with insufficient stored energy may consequently become stranded. In cases of short-notice evacuations, limited charging capacity can further endanger stranded EVs \cite{macdonald2021modelling}. Providing timely assistance to these vehicles is therefore essential for restoring mobility and helping affected passengers to reach safe locations. 
Mobile energy storage systems (MESSs) have emerged as a promising means of directly delivering energy to affected locations \cite{chuangpishit2023mobile,dugan2021application,kim2018enhancing}. MESS routing and scheduling have already been investigated for restoring electricity services following disruptions to power supply, motivating their consideration as mobile charging resources for stranded EVs \cite{yao2019rolling,abbasi2026resilience}. 
Alongside dedicated mobile storage, advances in vehicle-to-vehicle (V2V) charging create opportunities to use personal EVs as energy providers when suitably equipped \cite{shafiqurrahman2022electric}. This capability has been studied specifically in post-disaster vehicular networks \cite{xing2022uavs}, which highlights its potential role in emergency energy sharing.
These developments motivate a unified framework that coordinates dedicated MESS units and participating nearby personal EVs to restore the mobility of stranded vehicles after a disaster.

\subsection{Literature Review}

Mobile charging has been investigated as a means of assisting energy-depleted EVs and supplementing charging infrastructure. Cui et al. formulated this problem as a vehicle routing problem with time windows and recharging services as a mixed-integer linear program \cite{cui2018mobile}. Energy consumption during both travel and service delivery has been included in their model and battery recharging is possible at fixed stations. An extension of mobile charging operations to dynamically arriving requests was considered in \cite{tang2020online}, in which a service framework was designed based on scenario sampling dispatch policy, coupled with simulation-based planning of depot locations, fleet size, and battery capacity, and accommodated both emergency assistance and routine charging needs.
EV-to-EV energy sharing enables vehicles with surplus battery energy to assist those requiring charge, which creates a need to select suitable providers, encourage user participation, and coordinate service delivery. In \cite{zhang2018flexible}, Zhang et al. represented energy providers and consumers using a bipartite graph and developed matching mechanisms that account for social welfare and individual preferences. Connecting energy sharing with vehicle movement, Kabir et al. jointly optimized the routing and scheduling of battery-equipped charging trucks serving EVs at parking locations \cite{kabir2021joint}. Their formulation maximizes the number of served vehicles, and their solution approach uses Dantzig–Wolfe decomposition with master and pricing problems. More recently, jointly pricing and routing of discharging vehicles under time-window constraints was considered in \cite{cen2025optimal}, in which Cen et al. used variable neighborhood search to address larger instances.

Previous works have explored a range of modeling, scheduling, and application aspects of MESSs in resilience enhancement \cite{dugan2021application,lu2024mobile,aslam2025application,nazemi2021uncertainty}. Specific scenarios are considered, like earthquake \cite{rajabzadeh2022improving}, ice disaster \cite{guo2023mobile}, typhoon \cite{zhou2024bi}, rainfalls \cite{hua2023robust}, or the scheduling is solved for the general case. One attractive feature of MESSs that distinguishes them from other resilience enhancement methods is their flexibility and movability. This makes them great candidate for providing on-site assistance to stranded EVs. This potential has been explored in the literature. For example, Atmaja and Mirdanies developed a dispatch mechanism in \cite{atmaja2015electric} that sends storage-equipped mobile chargers to EVs unable to reach a fixed charging station, enabling energy delivery without a grid connection at the service location. Huang et al. incorporated emergency mobile charging into an intelligent energy-management framework, selecting suitable charging vehicles based on their locations, available energy, customer demand, and energy requirements for returning to a charging station \cite{huang2016intelligent}. Their framework also uses the A* algorithm to support rescue routing. Coordination of mobile-charger routing with battery inventory, charging, and swapping decisions was also considered through a bi-level optimization framework in \cite{wang2023collaborative}.

These coupled routing and energy decisions connect mobile assistance to graph algorithms for resource-constrained paths and vehicle routing. An exact labeling version of such an algorithm for the elementary shortest-path problem was developed in \cite{feillet2004exact}, with resource constraints and incorporated it into column generation for vehicle routing. This approach maintains resource information during path extension and uses dominance rules to eliminate unnecessary labels. Building on this methodology, Desaulniers et al. developed exact branch-price-and-cut algorithms for electric vehicle routing with time windows \cite{desaulniers2016exact}, considering different combinations of full or partial recharging and single or multiple charging visits. Their specialized labeling procedures illustrate how feasible routes can be generated while tracking the resources that determine routing and charging feasibility.

\subsection{Contributions}

Various aspects of mobile charging, EV-to-EV energy transfer, and disaster restoration have been addressed in previous studies, however, there remains a need for a unified framework that coordinates dedicated MESSs and participating personal EVs to restore the mobility of stranded EVs after a disaster in cases that immediate restoration is of high importance. Another less-studied area of focus is the computational cost of applying the methods that are used for this purposes. Given these limitations, in this paper, we aim to present such a formulation and propose a branch-and-price-based method as a computationally more efficient approach to solve the problem. Dedicated MESSs and participating personal EVs jointly provide energy assistance, expanding the available resources for timely restoration. The objective balances three weighted components, namely stranded EVs latency, traction energy consumed during helper movements, and the inconvenience imposed on participating EV owners, which will be detailed in the next section.

The main contributions of this paper are summarized as follows:
\begin{itemize}
    \item We formulate the coordinated deployment of MESSs and personal EVs to assist stranded EVs over the surviving road network. The framework jointly determines helper assignments, visiting sequences, and recharging decisions while considering each helper’s battery capacity, initial energy, protected reserve, travel energy consumption, transfer rate, and transfer efficiency.

    \item We develop a route-based solution procedure that combines column generation with branch-and-bound. A proximity-based initialization also constructs feasible initial routes and an incumbent solution, while exact pricing generates additional routes during optimization. The procedure certifies global optimality when the branch-and-bound search is completed.

    \item We evaluate the proposed method through numerical experiments and comparisons with the arc-based MILP formulation solved using Gurobi. The experiments examine computational performance and study the impact of objective coefficients, the number of stranded EVs, helper availability, transfer power, and recharging opportunities on cost components and the overall objective.
\end{itemize}

The remainder of this paper is organized as follows. Section II details the problem formulation and presents the arc-based solution. Section III describes the proposed branch-and-price method. The numerical simulation results are discussed in Section IV. Finally, Section V concludes the paper and provides potential directions for future research. 

\section{Arc-based MILP Formulation}
\label{sec:Arc-based MILP Formulation}

\subsection{Problem description}
In a post-outage emergency scenario, we consider a number of stranded EVs at known locations. Assistance is available from MESSs and privately owned charged EVs whose owners have agreed to participate in the restoration process. We refer to both types as ``helpers''. A number of charging stations that are able to provide electricity during emergency situations are also considered across the transportation network. The surviving transportation network is modeled as a graph, where nodes represent road intersections and edges represent road segments. Roads closed by the disaster are removed before dispatch. For any two nodes $u$ and $v$, a shortest path on the network determines the distance $d_{uv}$, travel time $\tau_{uv}$, and helper-specific traction-energy requirement $e_{uv}^h$. We assume constant travel speed and a constant, helper-specific energy consumption rate; consequently, a distance-shortest path also minimizes travel time and traction energy consumption.

A centralized, deterministic dispatch setting is considered for this problem. The DSO is assumed to know the surviving road network; the locations, delivered-energy demands ($E_s^d$), and priority weights ($\gamma_s^{\mathrm{str}}$) of all stranded EVs; the starting locations and energy characteristics of all helpers; and the locations and charging powers ($P_g^{\mathrm{ch}}$) of charging stations. The DSO then chooses which helper serves which stranded EV, the order of service, and any charging stops. Every stranded EV is served exactly once by one helper, and its energy demand cannot be divided among helpers. Each helper unit starts with an initial SoC ($E_h^0$), has battery capacity ($B_h$), and must maintain a protected reserve ($\underline E_h$) throughout its route. Delivering ($E_s^d$) to stranded EV ($s$) consumes ($E_s^d/\xi_h$) from the helper’s battery, where ($\xi_h$) is the transfer efficiency, and takes ($60E_s^d/P_h^{\mathrm{tr}}$) minutes at delivered transfer power ($P_h^{\mathrm{tr}}$). Requests are served sequentially, and recharging is possible before or between services. The objective used to compare feasible dispatch plans is specified in the next section. At a charging station, the helper recharges to some level at a constant charging power; and they are assumed to have sufficient capacity to serve helpers concurrently; charging queues, feeder limits, setup times, and failures arising during execution are outside the present model.

\subsection{Formulation and MILP-based solution}

The objective function consists of three terms: The latency cost of stranded EVs, the transportation cost, and the cost of discomfort imposed on charged participating EVs. The total objective is the weighted sum of these factors:

\begin{align}
\min \quad C_{\mathrm{total}}
={}&
\alpha
\sum_{s\in\mathcal{E}^{\mathrm{str}}}
\gamma_s^{\mathrm{str}}T_s
+
\beta
\sum_{h\in\mathcal{H}}
\sum_{(u,v)\in\mathcal{A}_h}
e_{uv}^{h}z_{uv}^{h}
\nonumber\\
&+
\gamma
\sum_{h\in\mathcal{E}^{\mathrm{chg}}}
\eta_h S_h .
\label{eq:milp_objective}
\end{align}

Here, $T_s$ denotes the restoration completion time of stranded EV $s$, whereas $S_h$ denotes the total time for which charged EV $h$ is employed, which includes all travel, energy-transfer, and charging times under operation. The discomfort coefficient $\eta_h$ is assumed to be zero for MESS units. 
To make this problem tractable, we present the arc-based MILP formulation of the problem in this section, which includes determining the set of assigned stranded EVs or charging station visits to each helper, represented by $y_v^h$; $v \in \mathcal{E}^{\mathrm{str}} \cup \mathcal{G}'$, and also determining the order of visit to stranded EVs and charging stations in that group, which $z_{uv}^h$; $(u,v)\in\mathcal{A}_h$ is responsible for handling that, where $\mathcal{A}_h\subseteq\mathcal{V}_h\times\mathcal{V}_h$, and $\mathcal{V}_h = \mathcal{E}^{\mathrm{str}} \cup \mathcal{G}' \cup \{o_h,\omega_f\}$. $o_h$ and $\omega_f$ represent the initial location of helper $h$ and the terminal state respectively. To handle multiple visits to charging stations, we define $\mathcal{G}'$ as follows:

\begin{equation}
    \mathcal{G}'
    =
    \left\{
    g_c^k:
    c\in\mathcal{G},\;
    k=1,\ldots,K
    \right\},
\end{equation}
where $K$ is the maximum number of visits allowed to each charging station.

We have the following set of constraints for this problem:

\begingroup
\setlength{\jot}{3pt}

\begin{align}
&\sum_{h\in\mathcal{H}} y_s^h = 1,
\quad \forall s\in\mathcal{E}^{\mathrm{str}},
\label{con:request_assignment}
\\
&\begin{aligned}
&\sum_{v:(o_h,v)\in\mathcal{A}_h}
    z_{o_hv}^h = 1,
\quad
\sum_{u:(u,\omega_f)\in\mathcal{A}_h}
    z_{u\omega_f}^h = 1, \\
&\forall h\in\mathcal{H},
\end{aligned}
\label{con:origin_terminal}
\\
&\begin{aligned}
&\sum_{u:(u,v)\in\mathcal{A}_h} z_{uv}^h
=
\sum_{w:(v,w)\in\mathcal{A}_h} z_{vw}^h
= y_v^h, \\
&\forall h\in\mathcal{H},\quad
 \forall v\in\mathcal{E}^{\mathrm{str}}\cup\mathcal{G}',
\end{aligned}
\label{con:flow_conservation}
\\
&\sum_{w\in\mathcal{E}^{\mathrm{str}}\cup\mathcal{G}'}
    z_{\omega_f w}^h = 0,
\quad \forall h\in\mathcal{H},
\label{con:terminal_no_departure}
\\
&\begin{aligned}
&y_{g_s^{k+1}}^h \le y_{g_s^k}^h,
\quad \forall h\in\mathcal{H}, \\
&\forall s\in\mathcal{G},\quad k=1,\ldots,K-1.
\end{aligned}
\label{con:station_copy_activation}
\end{align}

\endgroup

Constraint \ref{con:request_assignment} ensures that each stranded EV is assigned to exactly one helper unit. Constraint \ref{con:origin_terminal} requires each helper’s route to include exactly one arc leaving its initial location and exactly one arc entering the terminal state. Constraint \ref{con:flow_conservation} links node assignment to routing decisions: for each helper, every stranded EV or charging station visit has exactly one incoming arc and one outgoing arc, while no arc enters or leaves an unassigned node. This constraint prevents route bifurcation. Constraint \ref{con:terminal_no_departure} prohibits any departure from the terminal state, making it the endpoint of the route. Finally, constraint \ref{con:station_copy_activation} enforces sequential visits to charging stations copies: the \((k+1)\)-th visit to a station can occur only if the \(k\)-th visit already exists.

To prevent helper units themselves end up stranded, we need to enforce their protected energy reserve before visiting each $v$:

\begin{equation}
\underline{E}_h\,y_v^h
\le a_v^h
\le B_h\,y_v^h,
\qquad
\forall h\in\mathcal{H},\quad
\forall v\in\mathcal{E}^{\mathrm{str}}\cup\mathcal{G}',
\label{con:arrival_energy_bounds}
\end{equation}
where $a_v^h$ and $b_v^h$ represent the SoC of helper $u$ before and after each visit respectively. The rest of energy-related constrains and relationships are described as follows. For every helper $h\in\mathcal{H}$:

\begingroup
\setlength{\jot}{3pt}

\begin{align}
&b_g^h \le B_h y_g^h,
\quad g\in\mathcal{G}',
\label{con:station_departure_capacity}
\\
&a_{o_h}^h=b_{o_h}^h=E_h^0,
\label{con:initial_energy}
\\
&b_s^h
=a_s^h-\frac{E_s^d}{\xi_h}y_s^h,
\quad s\in\mathcal{E}^{\mathrm{str}},
\label{con:service_energy}
\\
&\begin{aligned}
&b_g^h=a_g^h+q_g^h, \\
&0\le q_g^h\le B_h y_g^h,
\quad g\in\mathcal{G}',
\end{aligned}
\label{con:recharge_balance}
\\
&a_{\omega_f}^h=b_{\omega_f}^h,
\label{con:terminal_energy_balance}
\\
&\begin{aligned}
a_v^h-b_u^h+e_{uv}^h
&\le M_e^h(1-z_{uv}^h), \\
a_v^h-b_u^h+e_{uv}^h
&\ge -M_e^h(1-z_{uv}^h), \\
&\quad (u,v)\in\mathcal{A}_h.
\end{aligned}
\label{con:energy_propagation}
\end{align}

\endgroup

Constraint \ref{con:station_departure_capacity} prevents overcharging during charging station visits. Constraint \ref{con:initial_energy} sets the initial SoCs. Constraints \ref{con:service_energy} and \ref{con:recharge_balance} link the SoC before and after visits to stranded Evs, and charging stations respectively. Arrival and departure SoCs are set to be equal to each other in the terminal state in \ref{con:terminal_energy_balance}. Also, constraint \ref{con:energy_propagation} links the arrival and departure SoCs after traversing a transportation edge. Using the big M formulation, we control this enforcement depending on whether the visit to $v$ has been made or not.  

Temporal relationships are also modeled as follows. For every helper $h\in\mathcal{H}$:

\begingroup
\setlength{\jot}{3pt}

\begin{align}
&\begin{aligned}
t_v^h-t_u^h-\theta_u^h-\tau_{uv}
&\le M_t^h(1-z_{uv}^h), \\
t_v^h-t_u^h-\theta_u^h-\tau_{uv}
&\ge -M_t^h(1-z_{uv}^h), \\
&\quad (u,v)\in\mathcal{A}_h,
\end{aligned}
\label{con:time_propagation}
\\
&\begin{aligned}
&T_s=\sum_{h\in\mathcal{H}}t_s^h, \\
&0\le t_s^h\le \overline{T}y_s^h,
\quad s\in\mathcal{E}^{\mathrm{str}},
\end{aligned}
\label{def:restoration_time}
\\
&t_{o_h}^h=0,
\quad 0\le t_{\omega_f}^h\le\overline{T}.
\label{con:initial_terminal_time}
\end{align}

\endgroup

Constraint~\eqref{con:time_propagation} relates the arrival times at two consecutive nodes along a helper's route by accounting for the travel time $\tau_{uv}$ along arc $(u,v)$ and the dwell time $\theta_u^h$ spent transferring energy or recharging at node $u$. The dwell time is calculated as follows:

\begin{equation}
\theta_v^h=
\begin{cases}
\displaystyle
\frac{E_v^d y_v^h}{P_h^{\mathrm{tr}}},
& v\in\mathcal{E}^{\mathrm{str}},
\\[3mm]
\displaystyle
\frac{q_v^h}{P_v^{\mathrm{ch}}},
& v\in\mathcal{G}',
\quad q_v^h=b_v^h-a_v^h,
\\[3mm]
0,
& v\in\{o_h,f\}.
\end{cases}
\qquad h\in\mathcal{H}.
\label{def:event_duration}
\end{equation}

Equation \ref{def:restoration_time} calculates the restoration time for each stranded EV. Constraint \ref{con:initial_terminal_time} sets the initial time to zero. Finally, the service time for helper $h$ can be calculated as $S_h = t_{\omega_f}^h$. 

\subsection{Size and computational complexity}
Although the proposed formulation contains only a polynomial number of variables, $O(|\mathcal{H}|(|\mathcal{E}^{str}|+K|\mathcal{G}|)^2)$, the number of possible assignments and routing combinations grows exponentially with the problem size. Ignoring charging stops, energy, and timing restrictions, the $|\mathcal{E}^{str}|$ stranded EVs can first be arranged in $|\mathcal{E}^{str}|!$ possible orders. Each ordered list can then be divided among $|\mathcal{H}|$ labeled helpers in $\binom{|\mathcal{E}^{str}|+|\mathcal{H}|-1}{|\mathcal{H}|-1}$ ways, allowing some helpers to receive empty routes. Therefore, the number of possible ordered assignments is $|\mathcal{E}^{str}|!\binom{|\mathcal{E}^{str}|+|\mathcal{H}|-1}{|\mathcal{H}|-1}$, which grows as $\Theta(|\mathcal{E}^{str}|!,|\mathcal{E}^{str}|^{|\mathcal{H}|-1})$ for fixed $|\mathcal{H}|$. Thus, even for a relatively small instance of \(|\mathcal{E}^{str}|=10\) stranded EVs and \(|\mathcal{H}|=5\) helper units, the number of possible ordered assignments would be on the order of billions. This expression characterizes the size of the underlying dispatch space rather than the running time of the MILP solver. Branch-and-bound may eliminate many combinations by pruning, while energy and timing constraints make many assignments infeasible. Nevertheless, the factorial growth indicates that the arc-based MILP becomes difficult as the number of stranded EVs increases. 
As a special case, the proposed formulation contains the open traveling salesperson problem. Consider a single helper with sufficient battery capacity, no charging station visits, and an objective consisting only of travel cost. The resulting problem seeks a minimum-cost route from the helper's origin to the terminal state such that each stranded EV is visited exactly once, which is NP-hard.

\section{Branch-and-Price-Based Formulation and Solution}
\label{sec:Branch-and-Price-Based Formulation and Solution}

As discussed in the previous section, the size of the problem grows very rapidly with the number of stranded EVs and helpers. Consequently, solving large instances using conventional MILP solvers can become computationally prohibitive. To address this challenge, we develop a branch-and-price solution method. We first reformulate the problem by introducing route variables instead of the assignment and arc variables used in the previous section, as described below:

\begin{align}
\min_{\lambda_{ur}\in\{0,1\}}
\quad
& \sum_{u\in\mathcal{U}}
  \sum_{r\in\mathcal{R}_u}
  c_{ur}\lambda_{ur}
\label{eq:route_master_objective}
\\
\text{s.t.}\quad
& \sum_{u\in\mathcal{U}}
  \sum_{r\in\mathcal{R}_u}
  a_{sur}\lambda_{ur}
  =1,
&& \forall s\in\mathcal{S},
\label{con:route_request_coverage}
\\
& \sum_{r\in\mathcal{R}_u}
  \lambda_{ur}
  =1,
&& \forall u\in\mathcal{U}.
\label{con:route_helper_selection}
\end{align}

\noindent where $\lambda_{ur}$ is the decision variable and is $1$ if route $r$ of helper $u$ is selected and is $0$ otherwise. $c_{ur}$ is the cost associated with this route, and can be shown to be equal to the overall objective when summed over all routes and helper units. Thus, the objective of the route-based formulation is equivalent to the objective function introduced in the previous formulation. Constraint \ref{con:route_request_coverage} ensures that each stranded EV is assigned to exactly one helper unit using the parameter $a_{sur}$ which is $1$ if stranded EV $s$ is included in the route $r$ from unit $u$ and is $0$ otherwise. Constraint \ref{con:route_helper_selection} requires exactly one route to be selected for each helper, preventing a helper from operating multiple routes. The set $\mathcal{R}_u$ contains all feasible routes available to helper $u$, including the idle route. Selecting the idle route represents the case in which the helper is not deployed.

\subsection{Pre-processing and online pruning}
\label{subsec:Pre-processing and online pruning}

To reduce the solution space, we can apply a few simple rules in the beginning to remove some of the infeasible routes.
Specifically, the initial arc $o_h$ → $v$ can be removed if its traction requirement exceeds $E_h^0$. For a EV first visit, adding its demand requirement gives an even stronger condition. This rule removes only that first move. It does not remove the EV from all later routes. Fist visits to charging stations can also be excluded if the increment leads to overcharging considering the initial SoC of the helper.
Second, an arbitrary arc $u$ → $v$ is impossible for the helper h when $\epsilon_{uv}^{h} > B_h - \underline{E}_h$. For a customer destination, we can extend this condition to include the demand as well: $\epsilon_{uv}^{h} + E^d_s/\xi_h > B_h - \underline{E}_h$. Furthermore, in the presence of heavy electric vehicles with high demands, all routes containing this vehicle should be excluded if a helper cannot meet the demand even with full SoC. A more general version of this condition would include consecutive EV visits. These are capacity-based transition tests and remain valid regardless of the initial state. A route containing such a transition is infeasible, although a route connecting the same services through a station can be feasible.
During running the algorithm, we keep track of infeasibility evaluation of routes in an online fashion, and reuse them in later iterations, so that infeasible routes are not re-evaluated. ``Online'' here means storing check results during optimization, so it is not referring to modeling new requests or changes.

\subsection{Branching, Bounds, and Column Generation}
\label{subsec:branch_and_price}

The route-based formulation contains one binary variable for every feasible route of every helper. Because the number of such routes can be extremely large, including all of them in the master problem can impose a computational burden. We therefore solve the problem using a branch-and-price-based method, which embeds column generation within a branch-and bound framework. Column generation solves the LP relaxation at each node, while branching enforces integrality.

We begin by relaxing the binary restrictions on the route selection variables. The resulting relaxed problem is:

\begin{align}
\min_{\lambda}\quad
& \sum_{u\in\mathcal{U}}
  \sum_{r\in\mathcal{R}_u}
  c_{ur}\lambda_{ur}
\label{eq:route_master_lp_objective}
\\
\text{s.t.}\quad
& \sum_{u\in\mathcal{U}}
  \sum_{r\in\mathcal{R}_u}
  a_{sur}\lambda_{ur}
  =1,
&& \forall s\in\mathcal{S},
\label{con:route_master_lp_coverage}
\\
& \sum_{r\in\mathcal{R}_u}
  \lambda_{ur}
  =1,
&& \forall u\in\mathcal{U},
\label{con:route_master_lp_helper}
\\
& \lambda_{ur}\geq 0,
&& \forall u\in\mathcal{U},\quad
   \forall r\in\mathcal{R}_u.
\label{con:route_master_lp_nonnegative}
\end{align}

To avoid dealing with the entire set of feasible routes at once, we initially consider a subset $\mathcal{R}'_u\subseteq\mathcal{R}_u$ for each helper $u$. Replacing \(\mathcal{R}_u\) with \(\mathcal{R}'_u\) defines the restricted master problem (RMP). The initial route sets must provide coverage of all stranded EVs and the idle route, for every helper. We can employ initialization procedures like proximity-based heuristics to construct such a feasible route collection. If a feasible initial RMP is unavailable, a Phase-I problem with artificial variables should be solved before optimizing the original objective.

Let \(\pi_s\) denote the dual variable associated with the coverage constraint for stranded EV \(s\) (\ref{con:route_master_lp_coverage}), and let \(\mu_u\) denote the dual variable associated with the route-selection constraint for helper \(u\) (\ref{con:route_master_lp_helper}). Since both sets of primal constraints are equalities, the defined dual variables are unrestricted. The dual of the RMP is:

\begin{align}
\max_{\pi,\mu}\quad
& \sum_{s\in\mathcal{S}}\pi_s
  +\sum_{u\in\mathcal{U}}\mu_u
\label{eq:rmp_dual_objective}
\\
\text{s.t.}\quad
& \sum_{s\in\mathcal{S}}a_{sur}\pi_s+\mu_u
  \leq c_{ur},
&& \forall u\in\mathcal{U},\quad
   \forall r\in\mathcal{R}'_u,
\label{con:rmp_dual_route}
\\
& \pi_s\in\mathbb{R},
&& \forall s\in\mathcal{S},
\notag\\
& \mu_u\in\mathbb{R},
&& \forall u\in\mathcal{U}.
\notag
\end{align}

Optimal dual solution \((\pi^*,\mu^*)\) can be obtained from solving the RMP. The reduced cost of a route \(r\in\mathcal{R}_u\) is:

\begin{equation}
\bar c_{ur}
=
c_{ur}
-\sum_{s\in\mathcal{S}}a_{sur}\pi_s^*
-\mu_u^*.
\label{eq:route_reduced_cost}
\end{equation}

A route with \(\bar c_{ur}<0\) violates its corresponding constraint in the
full dual and can potentially improve the current RMP solution. By solving a separate pricing problem, we can inspect the existence of such routes:

\begin{equation}
\rho_u
=
\min_{r\in\mathcal{R}_u}
\left\{
c_{ur}
-\sum_{s\in\mathcal{S}}a_{sur}\pi_s^*
-\mu_u^*
\right\},
\qquad u\in\mathcal{U}.
\label{eq:helper_pricing_problem}
\end{equation}

Each route in \eqref{eq:helper_pricing_problem} is constructed according to all feasibility conditions. If \(\rho_u<0 \), the corresponding route is added to \(\mathcal{R}'_u\), and the RMP is solved again. This process continues until $\rho_u\geq 0, \forall u\in\mathcal{U}$.
At that point, all omitted columns have nonnegative reduced costs. Therefore, by strong duality, the objective cannot improve.

Once the pricing problem proves that no negative-reduced-cost column exists, the obtained solution is optimal to the relaxed LP. If the solution is integral, it would also be optimal to the master LP, otherwise, it serves as a lower bound to the master LP. In that case, the node must be branched. To obtain branching decisions that can be enforced directly in the pricing problems, we define

\begin{equation}
x_{su}
=
\sum_{r\in\mathcal{R}_u}
a_{sur}\lambda_{ur},
\qquad
s\in\mathcal{S},\quad u\in\mathcal{U}.
\label{eq:implied_assignment}
\end{equation}

\(x_{su}\) can be interpreted as the extent to which stranded EV \(s\) is assigned to helper \(u\). If \(0<x_{su}<1\), two child nodes are created. The first child imposes \(x_{su}=0\) and forbids helper \(u\) from serving \(s\), while the second imposes \(x_{su}=1\), requiring helper \(u\) to serve \(s\). These decisions are enforced in both master and pricing problems at the corresponding child node.

A node is pruned if its full LP relaxation is infeasible, if its converged lower bound satisfies \(L_N\geq U\), or if an integer solution has been obtained. The obtained integer solution may update the lowest obtained upper bound. No feasible integer solution is discarded unless its node is infeasible or its lower bound is no better than the incumbent. When all nodes have been pruned, the incumbent solution is therefore globally optimal. Algorithm ~\ref{alg:Branch_and_price} summarizes the complete procedure.

\begin{algorithm}[t]
\caption{Branch-and-price algorithm}
\label{alg:Branch_and_price}
\small
\begin{algorithmic}[1]
\Require Feasible initial columns $\{\mathcal R'_u\}_{u\in\mathcal U}$,
         incumbent $\lambda^{\mathrm{inc}}$, and tolerance $\varepsilon$
\Ensure Optimal integer solution $\lambda^{\mathrm{inc}}$

\State $\mathcal Q\gets\{\mathsf{Root}\}$
\State $U\gets z(\lambda^{\mathrm{inc}})$

\While{$\mathcal Q\neq\varnothing$}
    \State Select and remove a node $N$ from $\mathcal Q$
    \State Retain columns compatible with the decisions at $N$

    \Repeat
        \State Solve the RMP and obtain
               $(z_N,\lambda^*,\pi^*,\mu^*)$
        \State $\mathcal C\gets\varnothing$

        \ForAll{$u\in\mathcal U$}
            \State $(r_u^*,\rho_u)
                   \gets\Call{Pricing}{u,N,\pi^*,\mu^*}$
            \If{$\rho_u<-\varepsilon$}
                \State $\mathcal C\gets
                       \mathcal C\cup\{(u,r_u^*)\}$
            \EndIf
        \EndFor

        \State Add the routes in $\mathcal C$ to the RMP
    \Until{$\mathcal C=\varnothing$}

    \If{$z_N\geq U-\varepsilon$}
        \State \textbf{continue}
    \EndIf

    \State Compute $x_{su}^*$ using
           \eqref{eq:implied_assignment}

    \If{all $x_{su}^*$ are integral}
        \State Recover an integer solution $\widehat{\lambda}$
        \If{$z(\widehat{\lambda})<U$}
            \State $(U,\lambda^{\mathrm{inc}})
                   \gets(z(\widehat{\lambda}),\widehat{\lambda})$
        \EndIf
    \Else
        \State Select $(\bar s,\bar u)$ with
               $0<x_{\bar s\bar u}^*<1$
        \State Create $N^0$ with $x_{\bar s\bar u}=0$
        \State Create $N^1$ with $x_{\bar s\bar u}=1$
        \State Insert $N^0$ and $N^1$ into $\mathcal Q$
    \EndIf
\EndWhile

\State \Return $(\lambda^{\mathrm{inc}},U)$
\end{algorithmic}
\end{algorithm}

\section{Simulation Results}
\label{sec:Simulation Results}

\begin{figure}[!t]
    \centering
    \includegraphics[width=\columnwidth]{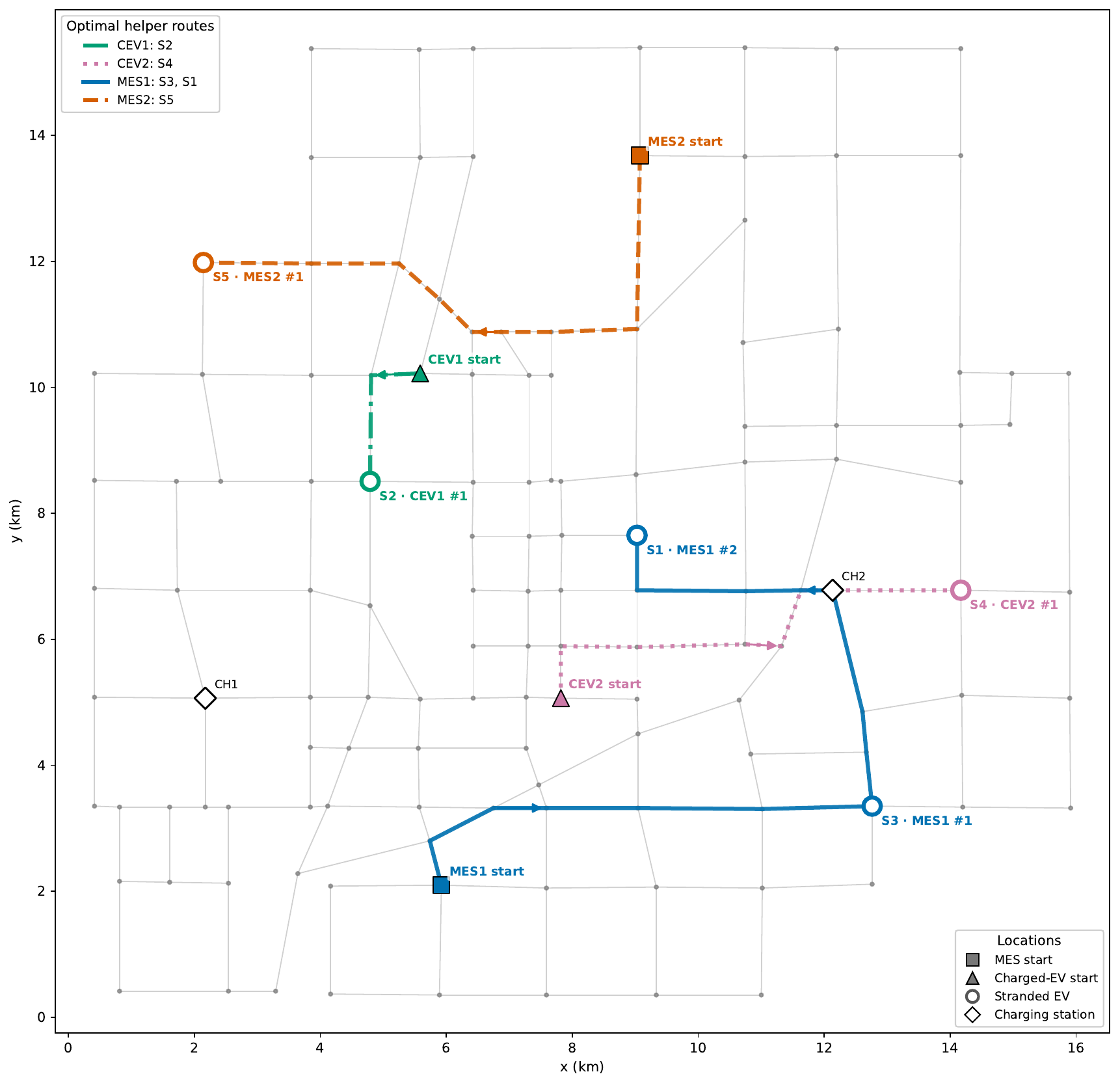}
    \caption{Optimal helper routes on the road network. Colors and line styles distinguish helpers, and arrows indicate travel direction. Request labels identify the assigned helper and service order.}
    \label{fig:optimal_solution_on_graph}
\end{figure}

Numerical experiments are conducted to evaluate the impact of different parameters on model's performance. In the simulations, we use a bidirectional road network with 131 nodes and 218 links, inspired by the road layout of Sioux Falls, South Dakota, depicted in Fig.~\ref{fig:optimal_solution_on_graph}.
All helpers are assumed to travel at the constant speed of 30 km/h with an energy transfer efficiency of 0.8. MESSs have battery capacity of 200-kWh, consume 0.45 kWh/km, and need to retain a 5-kWh reserve; the corresponding values for charged EVs are 40 kWh, 0.25 kWh/km, and 1 kWh. Charging stations provide 30 kW, and stranded-EV demands range from 2 to 10 kWh. Helpers original locations, stranded EVs, and charging stations are placed at specific nodes of the road network. Travel times and traction energy consumptions are calculated from shortest path distances and helper-specific operating parameters.  Restoration time is measured when the transfer of the demanded energy is completed. Charging station visits provide fixed energy increments, and the operating duration of each charged EV includes travel, energy transfer, and recharging times. Helpers may remain idle when their participation does not improve the objective.

The optimal solution for a test instance is illustrated in Fig. ~\ref{fig:optimal_solution_on_graph}. In this example, two MESSs and two charged EV are coordinated to restore five stranded EVs. MESS1 serves S3 followed by S1, while MESS2 serves S5. CEV1 and CEV2 are assigned to S2 and S4, respectively. The colored paths show the helper assignments and the order of visits along the road network. No stops for recharging are set at CH1 or CH2, indicating that the helpers' initial energy is sufficient for the entire operation.

\begin{figure}[!t]
    \centering
    \includegraphics[width=\columnwidth]{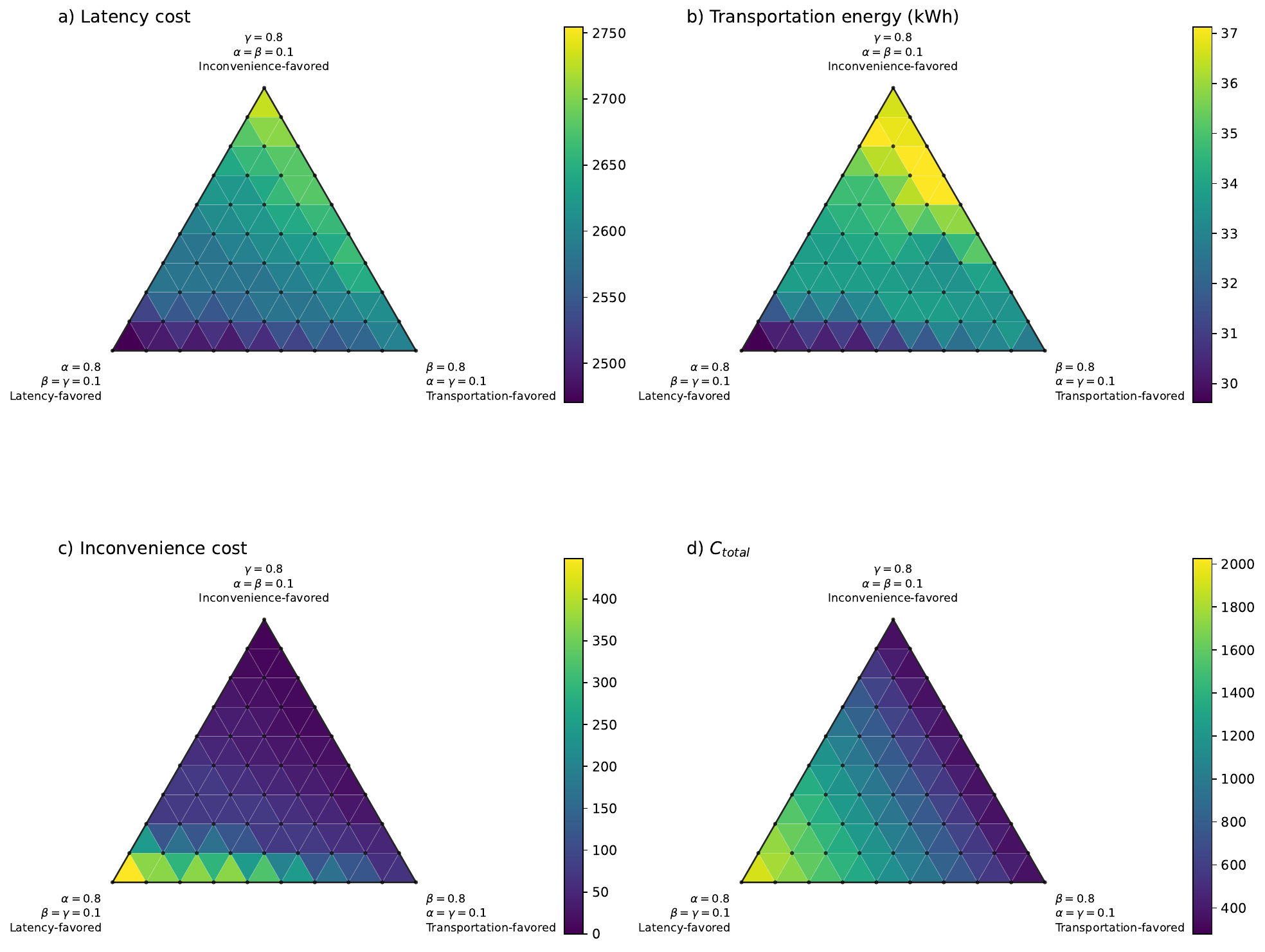}
    \caption{Sensitivity to the objective coefficients:
    (a) latency cost, (b) transportation energy,
    (c) inconvenience cost, and (d) weighted total objective.
    Black dots mark the 55 solved combinations satisfying
    $\alpha+\beta+\gamma=1$ and $\alpha,\beta,\gamma\geq0.1$.}
    \label{fig:coefficient_sensitivity}
\end{figure}

Fig.~\ref{fig:coefficient_sensitivity} illustrates how different combinations of objective coefficients affect the three cost components and the total objective value. 55 combinations are explored satisfying $\alpha+\beta+\gamma=1$ and $\alpha,\beta,\gamma\geq0.1$. Plots (a)--(c) report cost components, while plot (d) reports the weighted total objective. We can observe that as $\alpha$ increases, latency cost falls from a maximum of 2754.35 to a minimum of 2470.54. However, placing more weight on the inconvenience term instead, reduces that cost to zero, with higher latency and transportation energy. Transportation energy in Fig. ~\ref{fig:coefficient_sensitivity} (a) ranges from 29.63 to 37.12 kWh; interestingly, the minimum does not occur at the $\beta$-favored corner, possibly because of the impact of the other two coefficients and helper selection. The total objective ranges from \$279.08 to \$2024.19 and seems to be strongly influenced by the latency term.

\begin{figure}[!t]
    \centering
    \includegraphics[width=\columnwidth]{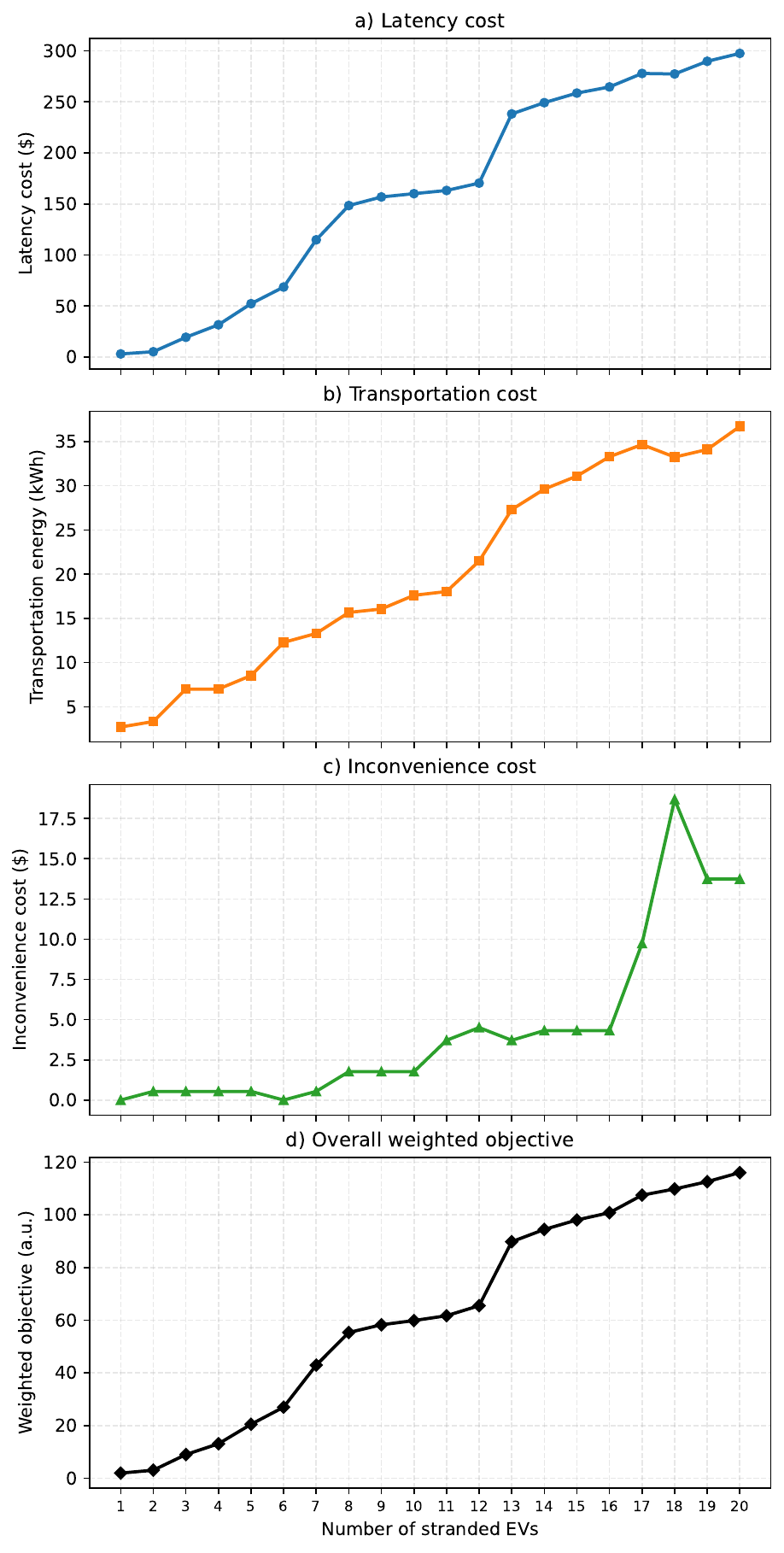}
    \caption{Effect of the number of stranded EVs on latency cost, transportation energy, inconvenience cost, and the unweighted total objective.}
    \label{fig:stranded_ev_count_sensitivity}
\end{figure}

The impact of number of stranded EVs on different cost terms has been explored in Fig. ~\ref{fig:stranded_ev_count_sensitivity}. As the number of stranded EVs increases from 1 to 20, all cost terms generally increase. The latency and transportation costs rise from approximately \$3.01 to \$289.10, and from 2.71 to 38.35 kWh respectively, while inconvenience term exhibits a more stepwise pattern, with pronounced increases at certain number of stranded EVs. These changes could reflect adjustments in the deployment and operating durations of charged EVs. Occasional decreases in inconvenience cost show that adding a request can lead to a different assignment and routing plan that reduces an individual component's inconvenience, even as the overall service demand increases.

\begin{figure}[!t]
    \centering
    \includegraphics[width=\columnwidth]{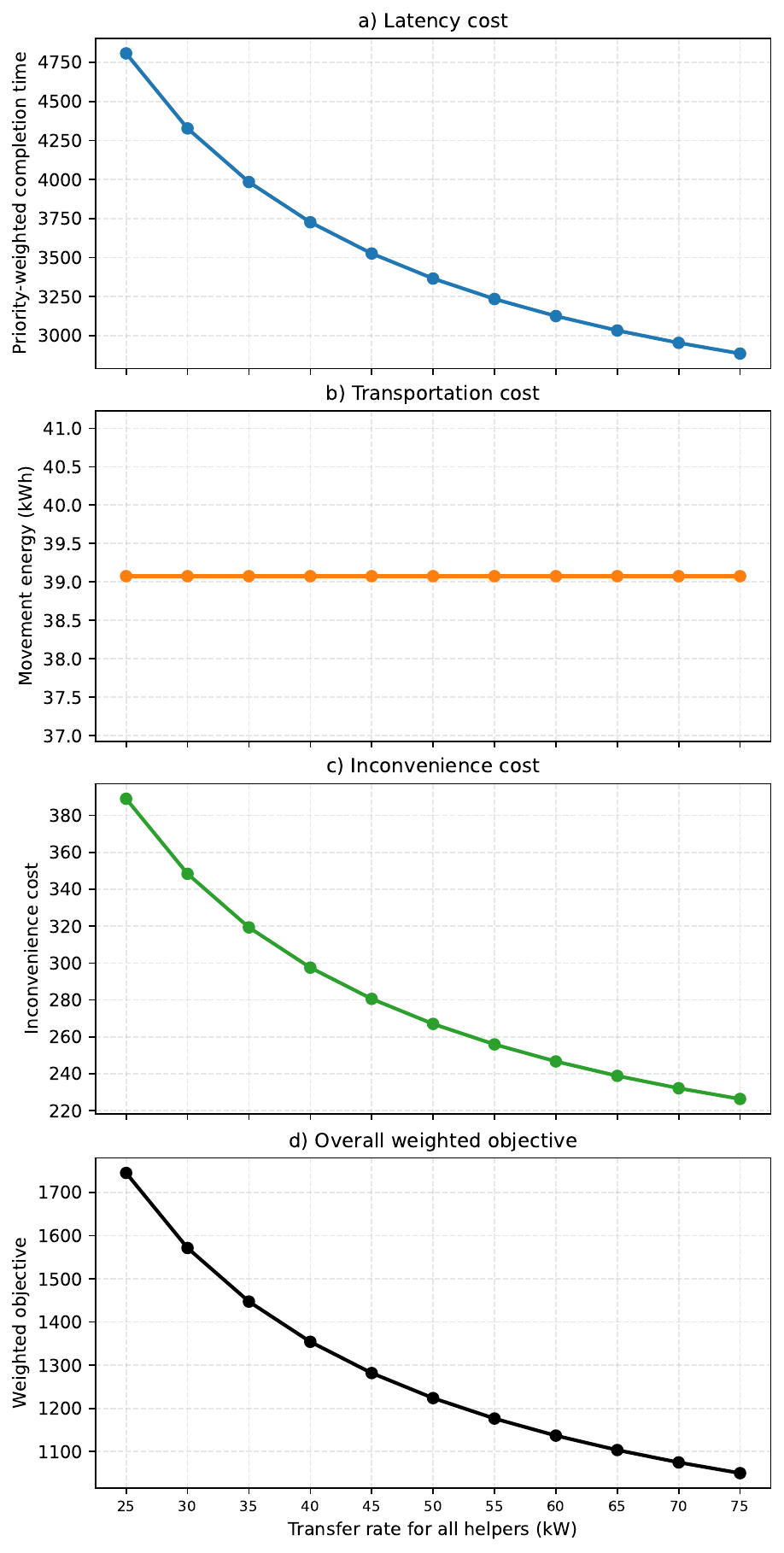}
    \caption{Sensitivity of (a) latency cost, (b) transportation energy, (c) inconvenience cost, and (d) the overall weighted objective to the transfer power of all helpers, varied from 25 to 75 kW in 5-kW increments.}
    \label{fig:transfer_rate_sensitivity}
\end{figure}

A sensitivity analysis to energy transfer rate is shown in Fig. ~\ref{fig:transfer_rate_sensitivity}. As expected, increasing this rate reduces latency and inconvenience costs significantly due to shorter service times. Fig. ~\ref{fig:transfer_rate_sensitivity} shows that these terms are reduced by approximately 40\% when the rate is increased from 25 to 75 kW for all helpers. However, the impact on the transportation energy cost is minimal because the selected route sequences remain the same across the tested rates. The weighted overall objective shows a 39.8\% improvement. However, the benefits become smaller at higher transfer rates, consistent with the inverse relationship between transfer duration and power.

Table~\ref{tab:runtime_comparison} compares the computation times of the proposed method and the arc-based MILP solved using Gurobi. As the number of stranded EVs increases from 10 to 15, Gurobi's runtime rises significantly from 15.0 to 2301.0~s, while the proposed method requires less than 1.0~s. For the tested instances with 20 or more stranded EVs, Gurobi's runtime exceeds 3600.0~s. In comparison, the proposed method requires 6.8 and 64.3~s for 20 and 25 of them, respectively. Although the runtime for the proposed method also increases with problem size, substantial computational savings are provided for up to 25 stranded EVs.

\begin{table}[!t]
    \caption{Runtime comparison between Gurobi and the branch-and-price-based method.}
    \label{tab:runtime_comparison}
    \centering
    \small
    \renewcommand{\arraystretch}{1.15}
    \begin{tabular*}{\columnwidth}{@{\extracolsep{\fill}}crr@{}}
        \toprule
        \shortstack{Number of\\stranded EVs} &
        \multicolumn{1}{c}{\shortstack{Gurobi\\time (s)}} &
        \multicolumn{1}{c}{\shortstack{Proposed method\\time (s)}} \\
        \midrule
        10 & 15.0   & 0.1  \\
        11 & 36.9   & 0.1  \\
        12 & 94.8   & 0.1  \\
        13 & 741.0 & 0.2  \\
        15 & 2301.0 & 0.8  \\
        20 & $>3600.0$ & 6.8  \\
        25 & $>3600.0$ & 64.3 \\
        \bottomrule
    \end{tabular*}
\end{table}

\section{Conclusion}
\label{sec:Conclusion}
In this paper, we presented a unified optimization framework for restoring stranded EVs on a transportation network following a disruption in power supply and charging infrastructure.
The framework combined deployment of MESSs and volunteer personal EVs, and jointly determined their optimal assignments, visiting sequences, and recharging decisions while respecting energy and operational constraints. Restoration latency, traction energy consumption, and the inconvenience on personal EVs were included in the objective through a weighted sum. An arc-based MILP formulation at first, and a route-based branch-and-price method, for more efficient computational performance, were developed to formulate the problem, with proximity-based initialization to provide initial feasible routes and an incumbent solution.

Numerical experiments demonstrated the computational superiority of the proposed branch-and-price method compared to the direct MILP optimization using Gurobi when tested on the bidirectional road network with 131 nodes and 218 links, inspired by the road layout of Sioux Falls, South Dakota. Sensitivity analysis on objective coefficients illustrated how different combination of them influence the balance among the three cost components and how charging capabilities affect restoration performance. Increasing transfer power was also observed to reduce latency and inconvenience, with smaller improvements at higher power levels. These findings emphasize the importance of jointly considering service priorities, helper capabilities, energy availability, and volunteer inconvenience in a stranded EVs restoration program.

Future work may introduce uncertainty to this formulation, like in travel times, changing road accessibility, and dynamically arriving requests. Incorporating uncertain volunteer availability and participation incentives would also further the application of the present framework to evolving conditions. 

\bibliographystyle{IEEEtran}
\bibliography{references}

@article{shi2022enhancing,
  title={Enhancing distribution system resilience against extreme weather events: Concept review, algorithm summary, and future vision},
  author={Shi, Qingxin and Liu, Wenxia and Zeng, Bo and Hui, Hongxun and Li, Fangxing},
  journal={Int. J. Electr. Power Energy Syst.},
  volume={138},
  pages={107860},
  year={2022},
  publisher={Elsevier}
}

@article{paul2024resilience,
  title={Resilience assessment and planning in power distribution systems: Past and future considerations},
  author={Paul, Shuva and Poudyal, Abodh and Poudel, Shiva and Dubey, Anamika and Wang, Zhaoyu},
  journal={Renew. Sustain. Energy Rev.},
  volume={189},
  pages={113991},
  year={2024},
  publisher={Elsevier}
}

@article{ge2019co,
  title={Co-optimization approach to post-storm recovery for interdependent power and transportation systems: Yinyin GE et al.},
  author={Ge, Yinyin and Du, Lili and Ye, Hongxing},
  journal={Journal of Modern Power Systems and Clean Energy},
  volume={7},
  number={4},
  pages={688--695},
  year={2019},
  publisher={Springer}
}

@article{macdonald2021modelling,
  title={Modelling electric vehicle charging network capacity and performance during short-notice evacuations},
  author={MacDonald, Craig David and Kattan, Lina and Layzell, David},
  journal={International journal of disaster risk reduction},
  volume={56},
  pages={102093},
  year={2021},
  publisher={Elsevier}
}

@article{adderly2018electric,
  title={Electric vehicles and natural disaster policy implications},
  author={Adderly, Shawn A and Manukian, Daria and Sullivan, Timothy D and Son, Mun},
  journal={Energy Policy},
  volume={112},
  pages={437--448},
  year={2018},
  publisher={Elsevier}
}

@article{chuangpishit2023mobile,
  title={Mobile energy storage systems: A grid-edge technology to enhance reliability and resilience},
  author={Chuangpishit, Shadi and Katiraei, Farid and Chalamala, Babu and Novosel, Damir},
  journal={IEEE Power Energy Mag.},
  volume={21},
  number={2},
  pages={97--105},
  year={2023},
  publisher={IEEE}
}

@article{dugan2021application,
  title={Application of mobile energy storage for enhancing power grid resilience: A review},
  author={Dugan, Jesse and Mohagheghi, Salman and Kroposki, Benjamin},
  journal={Energies},
  volume={14},
  number={20},
  pages={6476},
  year={2021},
  publisher={MDPI}
}

@article{kim2018enhancing,
  title={Enhancing distribution system resilience with mobile energy storage and microgrids},
  author={Kim, Jip and Dvorkin, Yury},
  journal={IEEE Trans. Smart Grid},
  volume={10},
  number={5},
  pages={4996--5006},
  year={2018},
  publisher={IEEE}
}

@article{yao2019rolling,
  title={Rolling optimization of mobile energy storage fleets for resilient service restoration},
  author={Yao, Shuhan and Wang, Peng and Liu, Xiaochuan and Zhang, Huajun and Zhao, Tianyang},
  journal={IEEE Transactions on Smart Grid},
  volume={11},
  number={2},
  pages={1030--1043},
  year={2019},
  publisher={IEEE}
}

@article{abbasi2026resilience,
  title={Resilience Enhancement of Distribution Grids Through a Three-Stage Framework for Scheduling Mobile Energy Storage Systems},
  author={Abbasi, Ali and Baker, Kyri},
  journal={arXiv preprint arXiv:2609.30606},
  year={2026}
}

@article{shafiqurrahman2022electric,
  title={Electric vehicle-to-vehicle energy transfer using on-board converters},
  author={Shafiqurrahman, Azizulrahman and Umesh, BS and Al Sayari, Naji and Khadkikar, Vinod},
  journal={IEEE Transactions on Transportation Electrification},
  volume={9},
  number={1},
  pages={1263--1272},
  year={2022},
  publisher={IEEE}
}

@article{xing2022uavs,
  title={UAVs-aided delay-tolerant blockchain secure offline transactions in post-disaster vehicular networks},
  author={Xing, Rui and Su, Zhou and Luan, Tom Hao and Xu, Qichao and Wang, Yuntao and Li, Ruidong},
  journal={IEEE Transactions on Vehicular Technology},
  volume={71},
  number={11},
  pages={12030--12043},
  year={2022},
  publisher={IEEE}
}

@article{cui2018mobile,
  title={The mobile charging vehicle routing problem with time windows and recharging services},
  author={Cui, Shaohua and Zhao, Hui and Chen, Hui and Zhang, Cuiping},
  journal={Computational intelligence and neuroscience},
  volume={2018},
  number={1},
  pages={5075916},
  year={2018},
  publisher={Wiley Online Library}
}

@article{tang2020online,
  title={Online-to-offline mobile charging system for electric vehicles: Strategic planning and online operation},
  author={Tang, Peng and He, Fang and Lin, Xi and Li, Meng},
  journal={Transportation Research Part D: Transport and Environment},
  volume={87},
  pages={102522},
  year={2020},
  publisher={Elsevier}
}

@article{zhang2018flexible,
  title={Flexible energy management protocol for cooperative EV-to-EV charging},
  author={Zhang, Rongqing and Cheng, Xiang and Yang, Liuqing},
  journal={IEEE Transactions on Intelligent Transportation Systems},
  volume={20},
  number={1},
  pages={172--184},
  year={2018},
  publisher={IEEE}
}

@article{kabir2021joint,
  title={Joint routing and scheduling of mobile charging infrastructure for V2V energy transfer},
  author={Kabir, Mohammad Ekramul and Sorkhoh, Ibrahim and Moussa, Bassam and Assi, Chadi},
  journal={IEEE Transactions on Intelligent Vehicles},
  volume={6},
  number={4},
  pages={736--746},
  year={2021},
  publisher={IEEE}
}

@article{cen2025optimal,
  title={Optimal pricing and vehicle routing of vehicle-to-vehicle charging platform with time windows},
  author={Cen, Xuekai and Yang, Xu and Ren, Kanghui and Liu, Wei and Lee, Enoch},
  journal={Transportation Research Part C: Emerging Technologies},
  volume={180},
  pages={105319},
  year={2025},
  publisher={Elsevier}
}

@article{lu2024mobile,
  title={Mobile energy-storage technology in power grid: A review of models and applications},
  author={Lu, Zhuoxin and Xu, Xiaoyuan and Yan, Zheng and Han, Dong and Xia, Shiwei},
  journal={Sustainability},
  volume={16},
  number={16},
  pages={6857},
  year={2024},
  publisher={MDPI}
}

@article{aslam2025application,
  title={Application of energy storage systems to enhance power system resilience: A critical review},
  author={Aslam, Muhammad Usman and Miah, Md Sazal and Amin, BM Ruhul and Shah, Rakibuzzaman and Amjady, Nima},
  journal={Energies},
  volume={18},
  number={14},
  pages={3883},
  year={2025},
  publisher={MDPI}
}

@article{nazemi2021uncertainty,
  title={Uncertainty-aware deployment of mobile energy storage systems for distribution grid resilience},
  author={Nazemi, Mostafa and Dehghanian, Payman and Lu, Xiaonan and Chen, Chen},
  journal={IEEE Transactions on Smart Grid},
  volume={12},
  number={4},
  pages={3200--3214},
  year={2021},
  publisher={IEEE}
}

@article{rajabzadeh2022improving,
  title={Improving the resilience of distribution network in coming across seismic damage using mobile battery energy storage system},
  author={Rajabzadeh, Mohammad and Kalantar, Mohsen},
  journal={J. Energy Storage},
  volume={52},
  pages={104891},
  year={2022},
  publisher={Elsevier}
}

@article{guo2023mobile,
  title={Mobile energy storage system scheduling strategy for improving the resilience of distribution networks under ice disasters},
  author={Guo, Xiaofang and Miao, Guixi and Wang, Xin and Yuan, Liang and Ma, Hengrui and Wang, Bo},
  journal={Processes},
  volume={11},
  number={12},
  pages={3339},
  year={2023},
  publisher={MDPI}
}

@article{zhou2024bi,
  title={A bi-level mobile energy storage pre-positioning method for distribution network coupled with transportation network against typhoon disaster},
  author={Zhou, Ke and Jin, Qingren and Feng, Bin and Wu, Lifang},
  journal={IET Renew. Power Gener.},
  volume={18},
  number={16},
  pages={3776--3787},
  year={2024},
  publisher={Wiley Online Library}
}

@article{hua2023robust,
  title={Robust emergency preparedness planning for resilience enhancement of energy-transportation nexus against extreme rainfalls},
  author={Hua, Zhihao and Zhou, Bin and Or, Siu Wing and Zhang, Jie and Li, Canbing and Wei, Juan},
  journal={IEEE Trans. Ind. Appl.},
  volume={60},
  number={1},
  pages={1196--1207},
  year={2023},
  publisher={IEEE}
}

@article{atmaja2015electric,
  title={Electric vehicle mobile charging station dispatch algorithm},
  author={Atmaja, Tinton Dwi and Mirdanies, Midriem},
  journal={Energy Procedia},
  volume={68},
  pages={326--335},
  year={2015},
  publisher={Elsevier}
}

@article{huang2016intelligent,
  title={An intelligent energy management mechanism for electric vehicles},
  author={Huang, Chenn-Jung and Hu, Kai-Wen and Chen, Heng-Ming and Liao, Hsiu-Hui and Tsai, Han Wen and Chien, Sheng-Yuan},
  journal={Applied Artificial Intelligence},
  volume={30},
  number={2},
  pages={125--152},
  year={2016},
  publisher={Taylor \& Francis}
}

@article{wang2023collaborative,
  title={Collaborative optimization of logistics and electricity for the mobile charging service system},
  author={Wang, Jiawei and Guo, Qinglai and Sun, Hongbin and Chen, Min},
  journal={Applied Energy},
  volume={336},
  pages={120845},
  year={2023},
  publisher={Elsevier}
}

@article{feillet2004exact,
  title={An exact algorithm for the elementary shortest path problem with resource constraints: Application to some vehicle routing problems},
  author={Feillet, Dominique and Dejax, Pierre and Gendreau, Michel and Gueguen, Cyrille},
  journal={Networks: An International Journal},
  volume={44},
  number={3},
  pages={216--229},
  year={2004},
  publisher={Wiley Online Library}
}

@article{desaulniers2016exact,
  title={Exact algorithms for electric vehicle-routing problems with time windows},
  author={Desaulniers, Guy and Errico, Fausto and Irnich, Stefan and Schneider, Michael},
  journal={Operations Research},
  volume={64},
  number={6},
  pages={1388--1405},
  year={2016},
  publisher={Informs}
}

\end{document}